\documentclass[journal]{IEEEtran}
\usepackage{amsmath}
\usepackage{amssymb}
\usepackage{amsthm}
\usepackage{graphicx}
\usepackage{booktabs}
\usepackage{multirow}
\usepackage{array}
\usepackage[table]{xcolor}
\usepackage[compatibility=false, font=footnotesize]{caption}
\usepackage[font=footnotesize, labelformat=parens, labelsep=space]{subcaption}
\usepackage{algorithm}
\usepackage{algpseudocode}
\usepackage{enumitem}
\usepackage{pifont}
\setlist[itemize]{leftmargin=*, topsep=2pt, itemsep=1pt, parsep=0pt}
\usepackage[style=ieee, backend=biber, maxnames=6, minnames=1, doi=false, url=false, isbn=false, dashed=false]{biblatex}
\usepackage{hyperref}
\hypersetup{colorlinks=true, allcolors=blue!60!black}
\usepackage[capitalize]{cleveref}
\crefname{figure}{Fig.}{Figs.}
\Crefname{figure}{Fig.}{Figs.}
\crefname{algorithm}{Alg.}{Algs.}
\Crefname{algorithm}{Alg.}{Algs.}
\crefname{definition}{Def.}{Defs.}
\Crefname{definition}{Def.}{Defs.}
\crefname{equation}{Eq.}{Eqs.}
\Crefname{equation}{Eq.}{Eqs.}
\crefname{table}{Table}{Tables}
\Crefname{table}{Table}{Tables}
\newcommand{\secmarkers}[1]{%
  \crefformat{#1}{\S##2##1##3}\Crefformat{#1}{\S##2##1##3}%
  \crefmultiformat{#1}{\S\S##2##1##3}{ and~##2##1##3}{, ##2##1##3}{, and~##2##1##3}%
  \Crefmultiformat{#1}{\S\S##2##1##3}{ and~##2##1##3}{, ##2##1##3}{, and~##2##1##3}%
  \crefrangeformat{#1}{\S\S##3##1##4--##5##2##6}\Crefrangeformat{#1}{\S\S##3##1##4--##5##2##6}}
\secmarkers{section}\secmarkers{subsection}

\newtheorem{definition}{Definition}

\newcommand{\tool}{DAxSyn}
\newcommand{\wce}{\mathrm{WCE}}
\newcommand{\mae}{\mathrm{MAE}}
\newcommand{\X}{\mathcal{X}}
\newcommand{\step}[1]{\ding{\numexpr181+#1\relax}} 

\definecolor{cblue}{HTML}{2A78D6}
\definecolor{corange}{HTML}{EB6834}
\definecolor{caqua}{HTML}{1BAF7A}
\definecolor{cink}{HTML}{2B2B2B}
\definecolor{cred}{HTML}{C8102E}

\title{\tool{}: Dependable Approximate Circuit Synthesis by Circuits and Input Co-Evolution}

\author{Sizhe~Zhang, \textit{Member, IEEE}, Mingzhe~Li, Dongning~Ma%
\thanks{\textit{(Corresponding author: Sizhe Zhang.)}}%
\thanks{Sizhe Zhang is with Nanjing University of Aeronautics and Astronautics, Nanjing, China (e-mail: szhang@nuaa.edu.cn).}%
\thanks{Mingzhe Li is with University of Notre Dame, Notre Dame, IN, USA (email: mli33@nd.edu)}
\thanks{Dongning Ma is with Mohamed bin Zayed University of Artificial Intelligence, Abu Dhabi, UAE (email: Dongning.Ma@mbzuai.ac.ae).}}%

\begin{document}

\maketitle

\begin{abstract}
Approximate circuits save area and energy in accelerators for machine learning by intentionally introducing errors. A bound on their worst-case error (WCE), i.e., the largest error that any input can cause, specifies the dependability of the system that deploys them. Most approximate logic synthesis methods bound only an average error. The methods that bound the WCE check it either exactly by brute force, at a cost that grows quickly with the circuit, or on a random sample of test inputs, where we show that error escapes happen frequently. Searches that check the WCE on a sample, evolutionary or greedy, often fail to detect these rare worst cases, since they overfit their tests. We present \tool{}, which closes these escapes by co-evolving the circuits with adversarial test inputs. Our experiments show that \tool{} keeps the WCE bounds that sampled search violates, without a cost in circuit size. On five functions with exhaustive ground truth, sampled evolutionary search violates 55 of 150 WCE bounds, whereas \tool{} keeps all of them. The adversary of \tool{} also finds the rare worst cases of designs in the existing approximate libraries. We further release a WCE-bound approximate computing library of 3076 approximate circuits across 16 different types of functional units.
\end{abstract}


\section{Introduction}
\label{sec:intro}
Approximate computing trades exactness for efficiency down to the arithmetic circuits by using inexact logic such as approximate functional units \cite{han2013approximate,mittal2016survey,mrazek2019alwann,leon2025approximate}. The errors of an approximate circuit are designed and deterministic functions of the input, so the dependability of a system that uses it relies on a specification of these errors. Throughout the development of approximate computing, numerous metrics have been proposed to characterize the error behaviors of the approximate design under test. The mean absolute error (MAE), the mean absolute percentage error (MAPE), the mean square error (MSE) and the bit error rate (BER) are all such metrics that describe the average degradation across the input space. Designers often estimate them on a sample of inputs when the input space is too large to enumerate. The worst-case error (WCE), on the contrary, bounds the largest deviation that any input can cause. The WCE is therefore the metric that supports guarantees for a datapath or a feedback loop. It also limits the damage of these errors on the critical path, e.g., the damage from an attacker who selects the inputs of a unit to maximize its error \cite{guesmi2021defensive}.

Approximate circuit designs are usually obtained in a generative way, either from a limited set of handwritten kernels, or from an exact golden reference design. For example, approximate logic synthesis (ALS) produces such circuits either greedily, by removing or substituting gates and signals while an error constraint holds \cite{schlachter2017design,venkataramani2013substitute,meng2020alsrac,hashemi2018blasys}, or by evolution in the style of Cartesian genetic programming (CGP) \cite{miller2000cartesian,vasicek2015evolutionary,mrazek2017evoapprox8b}. Most of these methods, however, constrain on the error rate or an average error, which are usualy estimated on random inputs \cite{venkataramani2013substitute,meng2020alsrac,su2018efficient}. The methods that bound the WCE will need to evaluate it exactly, by exhaustive simulation for up to about $2^{24}$ input assignments (to finish within reasonable time) or by formal methods whose cost also grows quickly with the circuit size \cite{ceska2017approximating,chandrasekharan2016approximation,meng2023mecals}.

Such random sampling based check of the WCE falls short for basically two reasons. First, \textbf{the worst case of a good approximate circuit is rare by design and is often the corner cases that are difficult to reach.} For example, on the 519 adders and multipliers of the widely used approximate circuit library EvoApproxLib \cite{mrazek2020libraries} which we certify in \cref{sec:eval-evo}, 115 of the 500 inexact circuits attain their WCE only on one single input. Second and more importantly, the search learns to exploit the gaps of its own tests. \textbf{A search that checks the WCE on a sample accepts every change that keeps the sampled error within the bound, so a pruning step or a mutation that removes gates and introduces a large error on an untested input looks like a free reduction in size.} Over thousands of such steps, the search moves its errors onto exactly the inputs that the sample omits, much as a machine learning model overfits its training data. On five functions with 16 input bits, evolutionary search on a sample of 1024 inputs returns circuits that exceed 55 of 150 WCE bounds, and greedy pruning returns circuits that exceed 41 of them (\cref{sec:eval-bounds}). \textbf{In the most extreme case, an integer square-root circuit synthesized under a WCE bound of zero, i.e., required to be exact, produces wrong outputs on about 10\% of all inputs while it passes all the sampled 1024 tests.}

\begin{figure*}[t]
\centering
\includegraphics[width=\textwidth]{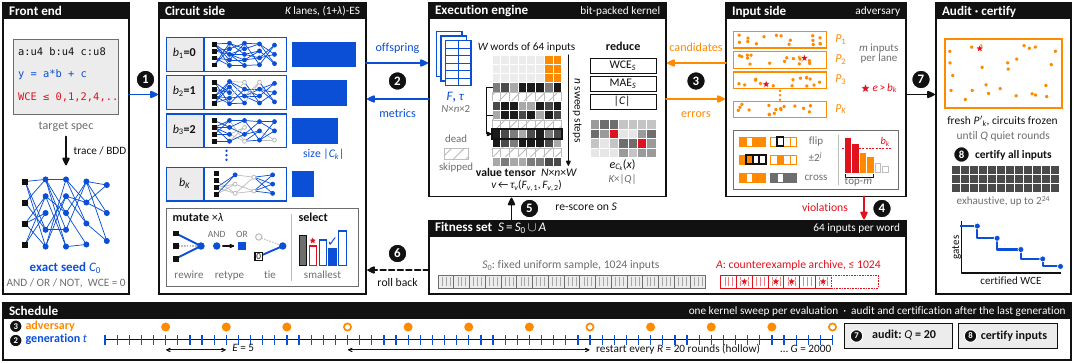}
\caption{Architecture of \tool{}. The markers \step{1} to \step{8} follow one run, from the exact seed circuit through the generations of the lanes and the adversary rounds to the audit and the certification. They match the markers of \cref{alg:coevo} and of the text.}
\label{fig:overview}
\end{figure*}

We present \tool{} (\cref{fig:overview}), which places an adversarial test generator inside the synthesis loop. \textbf{\tool{} co-evolves each approximate circuit with a population of inputs that evolves to maximize the error of that circuit, and by counterexample-guided synthesis.} Every input that breaks a bound stays in a persistent archive as a regression test. After the search, \tool{} audits the finished circuits with fresh input populations and certifies them exhaustively (if the input space permits) for verification of the effectiveness of this co-evolution. 

Co-evolution makes logic evaluation the bottleneck of synthesis, since a run needs to evaluate hundreds of thousands of candidate circuits on the fitness set and on the inputs of the adversary. We therefore seek to bring this evaluation onto the GPU. GPU logic simulators already accelerate the simulation of a fixed design \cite{gulati2008towards,zhang2020opportunities,zhang2022gatspi}, and \tool{} adapts this approach to a synthesis loop. \tool{} features a bit-parallel GPU simulator that serves both the circuit search and the adversary, packs 64 inputs into each word and evaluates a whole batch of candidate circuits in one kernel call. Each new circuit enters the simulator as data, so \tool{} avoids the rebuild of about half a second that a compiled simulator such as Verilator \cite{verilator} needs for every netlist. In that time, \tool{} evaluates about 1300 candidate circuits of an 8-bit multiplier. Our main contributions are as follows:
\begin{enumerate}[leftmargin=*, topsep=2pt, itemsep=1pt, parsep=0pt]
\item We identify optimization-induced error escapes as a failure mechanism of any search that checks the WCE on sampled inputs. We further quantify it for evolutionary and greedy ALS on functions with exhaustive ground truth (\cref{sec:problem,sec:eval-bounds}).
\item We present a worst-case co-evolution of circuits and adversarial inputs with a counterexample archive, rollback and a final audit, which guarantees that every returned circuit passes every collected test (\cref{sec:coevo}).
\item We bring the logic evaluation of approximate synthesis onto the GPU with a bit-packed simulator that serves both populations and takes each candidate circuit as data. It evaluates adder netlists $5.4\times$ to $7.4\times$ faster than Verilator (\cref{sec:arch,sec:eval-engine}).
\item We show that \tool{} keeps all 150 WCE bounds with circuits 2.0\% smaller than those of a search that tests every input. \tool{} also reduces the share of escaped bounds on a 20-input-bit multiplier from 63\% to 3\% and reaches the certified WCE of 493 of the 500 inexact EvoApprox circuits, which have up to $2^{32}$ inputs (\cref{sec:eval}).
\item We release a library of 3076 approximate circuits of 16 functions with certified error metrics and a witness input for each WCE. On the functions that it shares with EvoApproxLib, the library offers $1.8\times$ to $5.9\times$ as many WCE levels (\cref{sec:library}).
\end{enumerate}

The remainder of this paper is organized as follows: In \cref{sec:related}, we review the dependability of approximate hardware including the synthesis methods that produce approximate circuits and the techniques that \tool{} builds on. In \cref{sec:arch}, we state the problem and present the architecture of \tool{}, and in \cref{sec:coevo}, we detail the worst-case co-evolution of circuits and adversarial inputs. In \cref{sec:eval}, we evaluate \tool{} on functions with exhaustive ground truth and on the published circuits of EvoApproxLib, compare it with greedy ALS and characterize its engine. In \cref{sec:library}, we describe the released circuit library. In \cref{sec:limitations}, we discuss the implications and the future works, and in \cref{sec:conclusion}, we conclude the paper.

\section{Background and Related Work}
\label{sec:related}

\textbf{Approximate logic synthesis.} Hand-designed units such as the lower-part OR adder (LOA) \cite{mahdiani2010bio} approximate a fixed function. Automated ALS \cite{scarabottolo2020approximate} instead applies error-bounded transformations to an exact netlist. These transformations include the simplification with don't-cares of SALSA \cite{venkataramani2012salsa}, gate-level pruning (GLP) \cite{schlachter2017design}, the signal substitution of SASIMI \cite{venkataramani2013substitute}, the resubstitution under an approximate care set of ALSRAC \cite{meng2020alsrac}, the Boolean matrix factorization of BLASYS \cite{hashemi2018blasys} and approximation-aware rewriting \cite{chandrasekharan2016approximation}. Most of these methods constrain the error rate or an average error that Monte Carlo simulation estimates \cite{venkataramani2013substitute,meng2020alsrac,su2018efficient}. Recent work bounds the maximum error with a satisfiability check of each change, and simulation accelerates this check by discarding the changes that already fail on sampled inputs \cite{meng2023mecals,meng2026simulation}.

\textbf{Evolutionary approximation.} Evolutionary ALS evolves a feed-forward CGP genotype under an error constraint \cite{miller2000cartesian,vasicek2015evolutionary}. EvoApprox8b and EvoApproxLib collect thousands of circuits produced in this way, with widths of up to 128 bits \cite{mrazek2017evoapprox8b,mrazek2020libraries}. These works compute the error exhaustively for narrow circuits and formally for wide ones \cite{vasicek2019formal}, for instance with a time limit on each satisfiability query for 32-bit multipliers \cite{ceska2017approximating}. The formal queries dominate their run time. Sampled simulation is far cheaper and serves the average error well \cite{su2018efficient}, although it gives no guarantee on the WCE. \tool{} keeps the low cost of simulation and adds a search on the input side that targets the WCE.

\textbf{Co-evolution and counterexample-guided synthesis.} Hillis co-evolved sorting networks with parasitic test cases, which prevent overfitting to easy tests \cite{hillis1990coevolving}. Rosin and Belew preserve progress with a hall of fame of past opponents \cite{rosin1997new}. Counterexample-guided inductive synthesis alternates a synthesizer with a verifier that returns failing inputs \cite{solarlezama2006combinatorial}. \tool{} combines these ideas with an evolutionary input search in the role of the verifier, since an exact WCE query per generation is too expensive. Co-evolved fitness predictors evolve a small subset of tests that predicts an average-case fitness \cite{schmidt2008coevolution,sikulova2012coevolution}. The inputs of \tool{} instead evolve toward the worst case of each circuit, like a hardware fuzzer \cite{laeufer2018rfuzz} whose objective is the output error.

\textbf{Parallel logic and fault simulation.} Bit-parallel simulation evaluates a gate for 64 inputs with one word operation. Parallel-pattern fault simulation propagates many patterns through the faulty variants of a design \cite{bushnell2000essentials}, also on GPUs \cite{gulati2008towards,zhang2020opportunities,zhang2022gatspi}. \tool{} implements this scheme in PyTorch \cite{paszke2019pytorch} and simulates the candidate circuits of the search in the place of the faulty variants. The two are similar, since rewired gates and gates tied to constants correspond to stuck-at faults.

\textbf{Gap.} Most ALS methods leave the WCE unconstrained. The methods that bound it either pay for exact checks or rely on samples, which any optimizer that keeps undetected changes learns to evade. Test generation and fuzzing, on the other hand, target fixed designs outside the synthesis loop. \tool{} closes this gap by evolving the tests together with the circuits.

\section{The \tool{} Architecture}
\label{sec:arch}

\subsection{Problem Statement}
\label{sec:problem}

\begin{definition}[Target]
\label{def:target}
A target is a function $f:\X\to\mathbb{Z}$ on the input space $\X=\{0,1\}^{n}$, given by integer operands of stated widths and signedness and an integer expression over them, together with an output width $w_{\mathrm{out}}$.
\end{definition}

A circuit $C$ over the gate basis $\{\textsc{and},\textsc{or},\textsc{not}\}$ and the constants $0$ and $1$ computes a $w_{\mathrm{out}}$-bit value $C(x)$ for every $x\in\X$, with the error $e_C(x)=|C(x)-f(x)|$. For a set of inputs $S\subseteq\X$,
\begin{equation}
\label{eq:metrics}
\wce_S(C)=\max_{x\in S} e_C(x), \qquad \mae_S(C)=\frac{1}{|S|}\sum_{x\in S} e_C(x),
\end{equation}
and $\wce(C)=\wce_{\X}(C)$ is the true WCE. A sampled estimate satisfies $\wce_S(C)\le\wce(C)$, whereas the MAE on a uniform sample is an unbiased estimate of the true MAE.

\begin{definition}[Bounded synthesis]
\label{def:problem}
Given a target $f$ and a ladder of error bounds $b_1<b_2<\dots<b_K$, find for each $k$ a circuit $C_k$ of minimum size $|C_k|$ subject to $\wce(C_k)\le b_k$.
\end{definition}

The size $|C|$ counts the gates that remain after constant propagation, structural hashing and dead-logic removal, for every method of \cref{sec:eval}. The MAE-bounded variant replaces $\wce$ with $\mae$. A tool that cannot afford to evaluate all of $\X$ validates each candidate on a test set $S$, and this validation gives rise to the failure that \tool{} targets.

\begin{definition}[Error escape]
\label{def:escape}
A circuit $C$ that meets a bound $b$ on a test set $S\subseteq\X$, that is, $\wce_S(C)\le b$, escapes on $S$ if $\wce(C)>b$. Every input $x\in\X\setminus S$ with $e_C(x)>b$ is a witness of the escape.
\end{definition}

\textbf{Threat model.} We consider an adversary who controls the inputs of an approximate unit, knows or probes its function and selects inputs to maximize its error, for instance to steer a downstream classifier or controller. A WCE bound limits the damage that this adversary can cause, whereas an escape hands the adversary a witness. \tool{} employs the same kind of adversary during synthesis. Faults that perturb the circuit itself lie outside this model (\cref{sec:limitations}).

\subsection{System Overview}
\label{sec:overview}

\Cref{fig:overview} shows the architecture of \tool{}, whose markers reappear in \cref{alg:coevo} and in the text. \tool{} scores its circuits on the \emph{fitness set}, which starts as a random sample and grows with every input that breaks a bound. The front end compiles the target into an exact seed circuit \step{1} (\cref{sec:spec}). The circuit side holds $K$ lanes, one per bound. In each generation, every lane mutates its circuit and keeps the smallest offspring that meets its bound on the fitness set \step{2} (\cref{sec:lanes}). Every $E$ generations, one population of adversarial inputs per lane searches for the inputs with the largest error on the current circuits \step{3} (\cref{sec:adversary}). An input on which a lane exceeds its bound enters the counterexample archive \step{4}, which extends the fitness set \step{5}. A lane that fails on the extended set rolls back \step{6} (\cref{sec:archive}). After the last generation, an audit attacks the frozen circuits with fresh populations \step{7}, and exhaustive simulation certifies them where the input space permits \step{8} (\cref{sec:audit}). One simulation kernel serves both sides (\cref{sec:engine}).

\subsection{Specification Front End}
\label{sec:spec}

A designer specifies a target by its operand widths and a Python integer expression, such as \texttt{a*b+c} for a multiply-accumulate unit or a rounded sigmoid. \tool{} traces the expression through a library of exact arithmetic blocks to obtain the exact seed circuit. For an expression that this library does not cover, \tool{} falls back to a reduced ordered binary decision diagram per output bit \cite{bryant1986graph}. Optionally, each lane starts from the smallest circuit of the GLP trajectory that meets its bound.

\subsection{Error-Bounded Lanes}
\label{sec:lanes}

Each lane runs the $(1+\lambda)$ evolution strategy of CGP \cite{miller2000cartesian} under its bound \step{2}. An offspring arises from a point mutation, which rewires a fan-in or changes a gate type, or from a tie mutation, which connects every reader of a live gate to a constant, as GLP does in one step. The lane ranks the candidates first by the violation $\max(0,\wce_S(C)-b_k)$ on the fitness set $S$, then by size and finally by error, so the smallest circuit that meets the bound wins. An offspring also wins a full tie against its parent, which permits neutral drift.

\subsection{Execution Engine}
\label{sec:engine}

The lanes need the errors of their offspring on the fitness set \step{2}, and the adversary needs the errors of all lanes on its candidates \step{3}. Both sides thus request the outputs of a batch of circuits on a batch of inputs.

\textbf{Data layout.} A batch of $N$ circuits of $n$ nodes is a fan-in tensor $F\in\mathbb{N}^{N\times n\times 2}$ with a gate-type tensor $\tau\in\{\textsc{and},\textsc{or},\textsc{not}\}^{N\times n}$. The first $n_{\mathrm{in}}+2$ nodes are the primary inputs and the constants, and the last $w_{\mathrm{out}}$ nodes are the outputs. Every gate $v$ reads two nodes $F_{v,1}<F_{v,2}<v$, which makes every genotype acyclic, as in CGP, and gives all circuits of a batch one topological order. A set of $D$ input assignments occupies $W=\lceil D/64\rceil$ words per primary input, in which word $j$ of input $i$ holds bit $i$ of assignments $64j$ to $64j+63$.

\textbf{Kernel.} The kernel fills a value tensor of $N\times n\times W$ words in one topological sweep. In step $v$ of the sweep, it gathers the words of the two fan-ins of node $v$ for all circuits and words and applies the gate type of each circuit. The number of kernel launches therefore depends on $n$ alone, while $N$ and $W$ supply the data parallelism. The search batches the $K\lambda$ offspring of all lanes, and the adversary batches all lanes on all candidates, so each side issues one sweep per evaluation. The engine processes the words in chunks of at most $2^{25}$, which bounds the working set at 256~MB and permits the certification of $2^{24}$ inputs on one GPU. It skips the nodes that no circuit of the batch connects to an output. It reduces the outputs either to per-circuit metrics for selection or to per-circuit, per-input errors for the adversary.

\textbf{Size analysis.} Selection needs the size of every offspring after constant propagation and dead-logic removal. \tool{} computes these sizes for the whole batch on the device with two parallel fixed-point iterations. One iteration propagates constants forward within as many steps as the circuit is deep, and the other propagates liveness backward. Both fixed points are unique on a DAG and match a sequential traversal.

\section{Worst-Case Co-Evolution}
\label{sec:coevo}

The lanes score their circuits on the fitness set $S=S_0\cup A$, in which $S_0$ is a fixed uniform sample of $\X$ and $A$ is the archive of counterexamples, which starts empty. On $S_0$ alone, a lane is free to place its errors outside the sample, and the input side finds those inputs and moves them into $A$. The input side keeps one population $P_k$ of $m$ inputs per lane and runs one adversary round every $E$ generations, as \cref{alg:coevo} states.

\subsection{Adversarial Input Populations}
\label{sec:adversary}

Each population $P_k$ acts as a fuzzer for the circuit $C_k$ of its lane, with the error $e_{C_k}(x)$ as its objective \step{3}. An input is the integer that concatenates the operands, which is also its index in an exhaustive enumeration of $\X$. A mutation flips one to three bits, redraws one operand or nudges one operand by $\pm 2^{j}$, which moves along the carry and borrow chains that govern the error of arithmetic circuits. A crossover takes each operand from either parent. Each round pools the members of all populations with their mutants, crossovers and a few random immigrants, and it evaluates every lane on every candidate in one kernel call. Each population $P_k$ then keeps the $m$ candidates with the largest error on $C_k$, so each lane benefits from the discoveries of the others. A population tends to converge on a local maximum, while its lane can move its violations elsewhere. \tool{} therefore restarts all populations every $R$ rounds and keeps them large, with $m=64$ (\cref{sec:eval-adversary}).

\subsection{Counterexample Archive and Rollback}
\label{sec:archive}

A candidate $x$ with $e_{C_k}(x)>b_k$ is a counterexample. Each round adds up to $q$ counterexamples per lane to the archive \step{4}, which deduplicates its entries and, at capacity, drops those with the smallest error relative to any bound. After a round that adds an input, every lane re-scores its circuit on $S_0\cup A$ \step{5}. A lane that now violates its bound rolls back \step{6} to the smallest circuit that meets the bound among its recent checkpoints, its start circuit and the current circuits of the other lanes.

The rollback keeps every lane within its bound on the current fitness set $S_0\cup A$ after every adversary round. This invariant requires only that the start circuit of every lane meets its bound on all of $\X$, as the exact seed does. Lexicographic selection ranks a violation before the size, so a lane that meets its bound on $S$ never accepts an offspring that violates it while $S$ stays fixed. The fitness set grows only in an adversary round, after which every lane that violates its bound on the enlarged set rolls back. The start circuit of such a lane meets the bound on all of $\X$ and remains among the candidates of the rollback. Every returned circuit therefore passes all collected tests, $\wce_{S_0\cup A}(C_k)\le b_k$, and the guarantee on $\X$ rests on the adversary.

\subsection{Final Audit and Certification}
\label{sec:audit}

Circuits that a lane accepts in the last generations face few adversary rounds. \tool{} therefore audits the frozen final circuits \step{7} with fresh populations of $m_{\mathrm{a}}$ inputs per lane, since the populations of the run have converged on the earlier errors. The audit repeats rounds with archive updates and rollbacks until $Q$ consecutive rounds find no counterexample. \tool{} then certifies every returned circuit on all of $\X$ when $|\X|\le 2^{16}$ \step{8}, and it reports $\wce_{S_0\cup A}$ as a lower bound on the WCE otherwise.

\begin{algorithm}[t]
\caption{Worst-case co-evolution in \tool{}}
\label{alg:coevo}
\begin{algorithmic}[1]
\small
\Require target $f$, bounds $b_1<\dots<b_K$, sample $S_0$, generations $G$, period $E$, restart period $R$, audit window $Q$
\State $C_k\gets$ seed circuit, \ $P_k\gets$ random and corner inputs for all $k$, \ $A\gets\emptyset$ \Comment{\step{1}}
\For{$t=1,\dots,G$}
  \State evolve every lane one generation on $S_0\cup A$ \Comment{\step{2}}
  \If{$t \bmod E=0$}
    \If{$(t/E)\bmod R=0$} \ restart all $P_k$ \EndIf
    \State \Call{Round}{$P_1,\dots,P_K$}
  \EndIf
\EndFor
\State $P'_k\gets$ fresh populations of $m_{\mathrm{a}}$ inputs \Comment{audit, \step{7}}
\Repeat \ $c\gets$ \Call{Round}{$P'_1,\dots,P'_K$} \Until{$Q$ consecutive rounds with $c=0$}
\State certify on $\X$ if $|\X|\le 2^{16}$ \Comment{\step{8}}
\State \Return $C_1,\dots,C_K$
\Function{Round}{$P_1,\dots,P_K$}
  \State $\mathcal{Q}\gets$ members, mutants, crossovers, immigrants
  \State $e_{C_k}(x)$ for all $k$ and all $x\in\mathcal{Q}$ \Comment{one kernel call, \step{3}}
  \State $P_k\gets$ top-$m$ of $\mathcal{Q}$ by $e_{C_k}$ for all $k$
  \State $A\gets A\cup\{$up to $q$ inputs $x\in\mathcal{Q}$ with $e_{C_k}(x)>b_k$ per $k\}$ \Comment{\step{4}}
  \If{$A$ grew} re-score lanes on $S_0\cup A$ \step{5} and roll back \step{6} \EndIf
  \State \Return number of inputs added to $A$
\EndFunction
\end{algorithmic}
\end{algorithm}

\subsection{Cost Model}
\label{sec:cost}

An adversary round evaluates the $K$ circuits on about $(c+2)Km$ pooled candidates for $c$ mutants per member. Between two rounds, the search evaluates $E$ generations of $K\lambda$ offspring on $|S_0|+|A|$ inputs. The adversary therefore adds about $(c+2)Km/(E\lambda(|S_0|+|A|))$ to the evaluations of the search, or 12.5\% for $K=16$, $m=64$, $c=3$, $E=5$, $\lambda=8$ and $|S_0|=1024$. The archive adds a cost in proportion to its size. The total overhead therefore lies between 6\% and 37\% on the targets of \cref{sec:eval-bounds} and rises to 93\% to 99\% on mul10, whose archive fills its capacity of 1024 inputs.

\section{Evaluation}
\label{sec:eval}

We describe the methodology, measure the error escapes and the guarantee of \tool{}, explore the adversary, apply \tool{} to the published circuits of EvoApproxLib, compare the circuit quality under MAE bounds and characterize the engine.

\subsection{Platform and Methodology}
\label{sec:setup}

\textbf{Platform.} All experiments run on an Intel Core i9-14900K CPU with 32 hardware threads and 64~GB of memory and on an NVIDIA RTX~5090 GPU with 32~GB of memory. The software stack consists of Python~3.14, PyTorch~2.13 and CUDA~13.0. Every configuration runs on the GPU with three seeds, and we report circuit-input evaluations as the device-independent measure of search cost.

\textbf{Targets.} Five targets with 16 input bits provide exhaustive ground truth. They are an 8-bit adder (add8), the absolute difference $|a-b|$ (sad8), a multiply-accumulate unit $a\cdot b+c$ with 4-bit factors and an 8-bit addend (mac4), an 8-bit multiplier (mul8) and the integer square root of a 16-bit operand (isqrt16). Multipliers with 10-bit and 12-bit operands (mul10, mul12) serve as wide targets, which we certify after the run. The MAE study adds mul6 and a rounded sigmoid (sigmoid8), and \cref{sec:eval-evo} adds the 519 circuits of EvoApproxLib. The WCE bounds of a target are $0$ and the powers of two from $1$ to $2^{w_{\mathrm{out}}-2}$, between 8 and 24 per target.

\textbf{Configuration.} All runs use $\lambda=8$ offspring with up to three gene changes, a tie-mutation share of 25\%, 2000 generations and $|S_0|=1024$. The adversary runs every $E=5$ generations with $m=64$ inputs per lane, restarts every $R=20$ rounds and adds up to $q=4$ counterexamples per lane and round to an archive of 1024 inputs. The audit uses $m_{\mathrm{a}}=64$ and $Q=20$.

\textbf{Arms.} \emph{Sample only} runs the lanes on $S_0$ without an adversary. \emph{Larger sample} runs them on a uniform sample with the evaluation budget of \tool{}, between 1074 and 1414 inputs. \emph{All-input fitness} runs them on all $2^{16}$ inputs at $64\times$ the cost per generation and serves as the reference for circuit size. \emph{GLP} runs gate-level pruning with $S_0$ as its error oracle. Sample only and GLP thus represent evolutionary and greedy ALS under the same sampled validation.

\subsection{Error Escapes under Sampled Validation}
\label{sec:eval-bounds}

\begin{table*}[t]
\centering
\caption{WCE-bounded synthesis with a 1024-input fitness sample over three seeds, with every circuit certified on all $2^{16}$ inputs.}
\label{tab:bounds}
\setlength{\tabcolsep}{4.2pt}
\begin{tabular}{@{}lcc ccccc cccc cc@{}}
\toprule
& & & \multicolumn{5}{c}{Violated bounds} & \multicolumn{4}{c}{Total gates (certified)} & \multicolumn{2}{c}{Evaluations} \\
\cmidrule(lr){4-8} \cmidrule(lr){9-12} \cmidrule(l){13-14}
Target & Bounds & Exact & Sample & Larger & GLP & \tool{} & All-input & Sample & Larger & \tool{} & All-input & \tool{} & All-input \\
\midrule
add8 & 9 & 67 & 1 & 1 & 0 & \textbf{0} & 0 & 346 & 347 & 352 & 347 & $1.06\times$ & $64\times$ \\
sad8 & 8 & 134 & 6 & 5 & 6 & \textbf{0} & 0 & 628 & 627 & 612 & 605 & $1.06\times$ & $64\times$ \\
mac4 & 9 & 171 & 9 & 7 & 0 & \textbf{0} & 0 & 1065 & 1046 & 983 & 1021 & $1.08\times$ & $64\times$ \\
mul8 & 16 & 528 & 25 & 25 & 22 & \textbf{0} & 0 & 6009 & 6042 & 5520 & 5685 & $1.37\times$ & $64\times$ \\
isqrt16 & 8 & 1492 & 14 & 13 & 13 & \textbf{0} & 0 & 6203 & 5882 & 2806 & 2820 & $1.28\times$ & $64\times$ \\
\midrule
Total & 50 & & 55 & 51 & 41 & \textbf{0} & 0 & 14250 & 13944 & \textbf{10274} & 10478 & & \\
\bottomrule
\end{tabular}
\end{table*}

\begin{figure*}[t]
\centering
\includegraphics{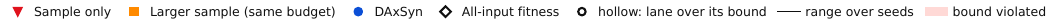}\\[1pt]
\begin{subfigure}[t]{0.195\textwidth}\centering\includegraphics{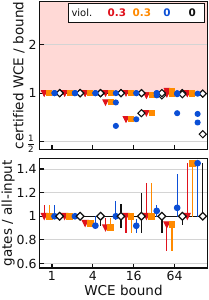}\caption{add8}\label{fig:bounds-add8}\end{subfigure}\hfill%
\begin{subfigure}[t]{0.195\textwidth}\centering\includegraphics{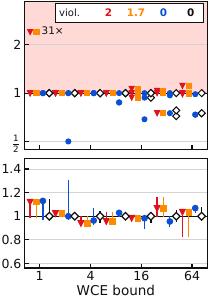}\caption{sad8}\label{fig:bounds-sad8}\end{subfigure}\hfill%
\begin{subfigure}[t]{0.195\textwidth}\centering\includegraphics{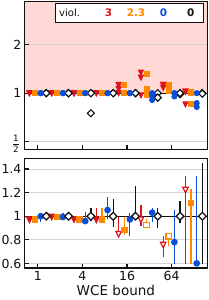}\caption{mac4}\label{fig:bounds-mac4}\end{subfigure}\hfill%
\begin{subfigure}[t]{0.195\textwidth}\centering\includegraphics{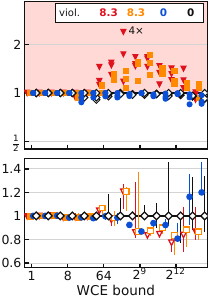}\caption{mul8}\label{fig:bounds-mul8}\end{subfigure}\hfill%
\begin{subfigure}[t]{0.195\textwidth}\centering\includegraphics{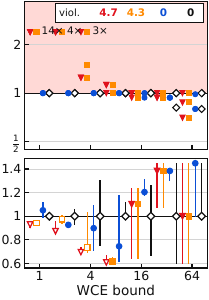}\caption{isqrt16}\label{fig:bounds-isqrt16}\end{subfigure}
\caption{Lane-by-lane results of \cref{tab:bounds}. The upper row shows the certified WCE of each lane relative to its bound, with violations in the shaded region. The lower row shows the size of each lane relative to the lane of all-input fitness with the same bound.}
\label{fig:bounds}
\end{figure*}

\Cref{tab:bounds} and \cref{fig:bounds} report the results. A bound counts as violated once for every lane whose certified WCE exceeds it, summed over the seeds. For each bound, the gate total takes the smallest circuit of an arm that meets the bound, averaged over the seeds, or the exact circuit if the arm misses the bound, and it sums these sizes over all bounds.

Sample-only search lets 55 of 150 bounds escape in the sense of \cref{def:escape}, mostly on the larger targets. These escapes include 25 of 48 mul8 lanes, whose certified WCEs reach $3.8\times$ the bound, and 14 of 24 isqrt16 lanes. The larger sample still violates 51 bounds and GLP 41, so neither a few hundred additional random inputs nor a greedy search removes the problem. \tool{} violates none of the 150 bounds. Its audit corrects lanes in only two of the fifteen runs, so the adversary rounds capture almost every violation during the run. \Cref{fig:exceedance} shows that the share of lanes over their bound drops from 37\% to zero, with a tail of $31\times$ the bound for sample-only search. On mul10, sample-only search violates 38 of 60 bounds, by up to 98\%. \tool{} violates 2 bounds in one seed, by 1.4\% and 1.8\% on 4 and 3 of the $2^{20}$ inputs.

\Cref{fig:rarity} relates each violated lane to the share of the input space on which it exceeds its bound. Of the 93 violating lanes of sample-only search on the five targets and on mul10, 76 exceed their bound on more than one input in 1024. A fresh sample of 1024 inputs would thus expose them in expectation. Their own sample, however, contains no violating input, since selection moves the errors onto the inputs that the sample omits. At the extreme, the isqrt16 lane with a bound of 0 shrinks the exact circuit from 1492 to about 1230 gates. It produces wrong outputs, by up to 7, on 9.9\% to 11.4\% of all inputs, while it stays exact on its 1024 sampled inputs. The lanes of \tool{} that violate their bound before the audit lie below the threshold of one input in 1024, which leaves only rare inputs to the audit.

The guarantee costs little in circuit size. The total gate count of \tool{} lies 2.0\% below that of all-input fitness, with per-target differences between $-3.7\%$ and $+1.4\%$. The certified total of sample-only search lies 39\% above it, since a violating lane contributes no circuit for its bound. \tool{} needs $1.06\times$ to $1.37\times$ the evaluations of sample-only search, an overhead that grows with the archive, which holds 303 to 366 inputs on mul8 and isqrt16. The cost of \tool{} depends on the sample and the archive, whereas the cost of all-input fitness grows with $|\X|$. On these small targets, the GPU absorbs this cost, and all-input fitness takes $0.9\times$ to $3.8\times$ the wall-clock time of \tool{}.

\subsection{Adversary Design Space}
\label{sec:eval-adversary}

\begin{figure*}[t]
\centering
\begin{subfigure}[t]{0.245\textwidth}\centering\includegraphics{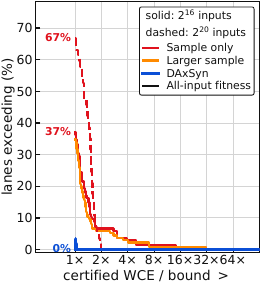}\caption{Bound exceedance}\label{fig:exceedance}\end{subfigure}\hfill%
\begin{subfigure}[t]{0.245\textwidth}\centering\includegraphics{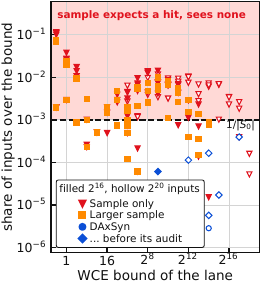}\caption{Rarity of violating inputs}\label{fig:rarity}\end{subfigure}\hfill%
\begin{subfigure}[t]{0.245\textwidth}\centering\includegraphics{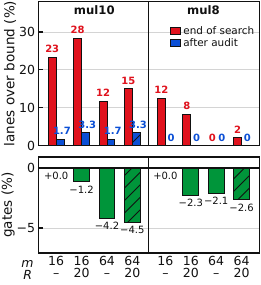}\caption{Adversary configurations}\label{fig:dse}\end{subfigure}\hfill%
\begin{subfigure}[t]{0.245\textwidth}\centering\includegraphics{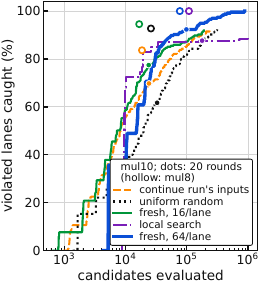}\caption{Audit strategies}\label{fig:audit}\end{subfigure}
\caption{Worst-case behavior of the lanes over all targets and seeds (a, b), design of the adversary on mul10 (c), with the configuration of \tool{} hatched, and comparison of audit strategies on mul10 and mul8 (d).}
\label{fig:adversary}
\end{figure*}

We study the adversary on mul10, whose $2^{20}$ inputs we certify before and after the audit. A sample of 1024 inputs covers a much smaller share of this input space than of the 16-bit targets of \cref{tab:bounds}. With 16 inputs per lane and no restarts, which is the configuration of a first version of \tool{}, 23\% of the mul10 lanes end the search over their bound, against 13\% on mul8. The violating mul10 lanes exceed their bound on 1 to 1038 of the $2^{20}$ inputs.

\Cref{fig:audit} replays audit strategies on the frozen pre-audit circuits of the twelve mul10 runs, five times each. Within the 20-round window of the audit, continuing the populations of the run detects 70\% of the 47 violated lanes, since these populations have converged on earlier errors. Uniform random sampling detects 62\% with 36\% more candidates per round. A fresh population of 16 inputs detects 77\%. A hill climb over one-bit flips and $\pm2^{j}$ nudges from the worst known inputs detects 88\% before it stalls. A fresh population of 64 inputs per lane detects 92\% within the window and every violated lane with more rounds. On mul8, random sampling detects 93\%, since 20 rounds cover a large share of $2^{16}$ inputs, an advantage that disappears on the wider target.

\Cref{fig:dse} shows that a stronger adversary during the run also spares the audit many rollbacks. Populations of 64 inputs per lane reduce the lanes over their bound at the end of the search from 23\% to 12\%. They also yield final circuits 4.2\% and 4.5\% smaller in total at $1.15\times$ the evaluations, since lanes that meet their counterexamples early adapt to them. Restarts every 20 rounds show no consistent effect, and \tool{} keeps them as a safeguard for long runs. The audit corrects 41 of the 47 violated lanes. The other six exceed their bound by 1.2\% to 9.5\% on 1 to 24 inputs, so the reported WCE remains a lower bound beyond exhaustive certification.

\subsection{Worst Cases of Published Circuits}
\label{sec:eval-evo}

\begin{figure*}[t]
\centering
\includegraphics{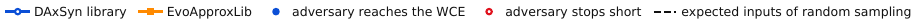}\\[1pt]
\begin{subfigure}[t]{0.31\textwidth}\centering\includegraphics{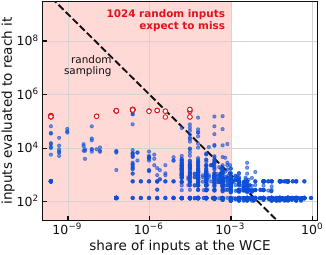}\caption{Adversary runs}\label{fig:evo-witness}\end{subfigure}\hfill%
\begin{subfigure}[t]{0.225\textwidth}\centering\includegraphics{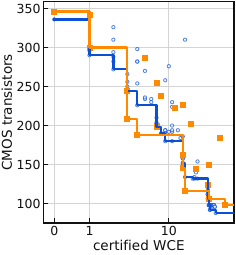}\caption{add8}\label{fig:evo-add8}\end{subfigure}\hfill%
\begin{subfigure}[t]{0.225\textwidth}\centering\includegraphics{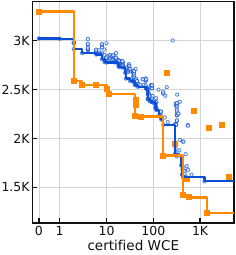}\caption{mul8}\label{fig:evo-mul8}\end{subfigure}\hfill%
\begin{subfigure}[t]{0.225\textwidth}\centering\includegraphics{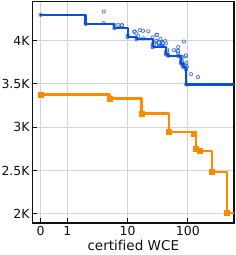}\caption{mul8s}\label{fig:evo-mul8s}\end{subfigure}
\caption{The circuits of EvoApproxLib. (a) Inputs that the adversary evaluates until it reaches the certified WCE of a circuit, against the share of the input space that attains the WCE, for three runs per circuit. (b--d) CMOS transistors against certified WCE for the circuits of both libraries within the quality floor, with the smallest circuit at or below each WCE as a step line.}
\label{fig:evo}
\end{figure*}

We apply the certifier and the adversary of \tool{} to circuits that \tool{} did not synthesize, namely the 519 distinct adders and multipliers of EvoApproxLib LITE, the public subset of EvoApproxLib \cite{mrazek2020libraries}. These circuits cover 21 functions with $2^{10}$ to $2^{32}$ inputs. We flatten each Verilog netlist with Yosys \cite{wolf2013yosys} into the gate basis of \tool{} and certify it on every input. For the $2^{32}$ inputs of the 16-bit circuits, a bit-sliced C program on 32 threads takes about 4~s per multiplier. We then attack each frozen circuit with three adversary seeds for up to about 280\,000 evaluated inputs.

\textbf{Certified metrics.} The certified WCE matches the reported value for 518 circuits, which confirms that a library that pays for exact evaluation reports correct worst cases. The Verilog netlist of mul11u\_0DX differs from its C model in one output bit, and the library reports the WCE of the C model, 252\,964, which exceeds the certified 206\,001.

\textbf{Rarity.} \Cref{fig:evo-witness} relates each adversary run to the share of inputs that attain the WCE of its circuit. Of the 500 inexact circuits, 115 attain their WCE on a single input, and the median share of inputs that attain the WCE is $6.1\times10^{-4}$. For 251 circuits, a uniform sample of 1024 inputs is more likely to miss the WCE than to contain it. Even $10^{6}$ inputs miss the WCE with a probability above one half for 52 of the 180 circuits with $2^{22}$ or more inputs. A characterization by random simulation, which suffices for the average error, thus underestimates the WCE of many published circuits.

\textbf{Adversary.} The adversary reaches the certified WCE in all three seeds for 477 circuits and in at least one seed for 493, and every other run ends at 96.7\% or more of the WCE. For a WCE that occurs on fewer than one input in a million, the median successful run evaluates 585 inputs, whereas random sampling needs $1.7\times10^{7}$ in expectation. The population reaches the WCE this fast because it follows the inputs with large errors toward the worst case.

\textbf{Size at equal WCE.} \Cref{fig:evo-add8,fig:evo-mul8,fig:evo-mul8s} compare both libraries within the quality floor of \cref{sec:library} by the transistor count of the CMOS mapping of Yosys and ABC. This mapping re-synthesizes both netlists and does not favor the gate basis of \tool{}. The smallest \tool{} adder with an equal or lower WCE needs fewer transistors than 17 of the 23 EvoApprox adders, at a median ratio of $0.92\times$, and fewer gates than 22. On mul8, \tool{} needs fewer gates for 16 of 21 circuits and fewer transistors for 6, at a median ratio of $1.11\times$. On mul8s, EvoApprox is smaller throughout, by a median of $1.27\times$. This gap already separates the exact circuits, since the signed multiplier that \tool{} traces maps to 4296 transistors and that of EvoApprox to 3376. Within the floor, \tool{} offers 29, 117 and 44 distinct WCE values on add8, mul8 and mul8s, against 16, 20 and 9 for EvoApprox.

\subsection{Circuit Quality under Mean-Error Bounds}
\label{sec:eval-mae}

\begin{figure*}[t]
\centering
\includegraphics{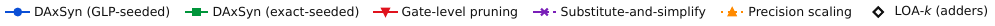}\\[1pt]
\begin{subfigure}[t]{0.195\textwidth}\centering\includegraphics{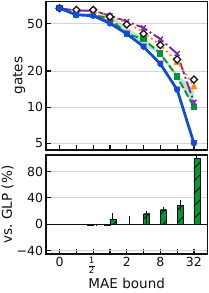}\caption{add8}\label{fig:mae-add8}\end{subfigure}\hfill%
\begin{subfigure}[t]{0.195\textwidth}\centering\includegraphics{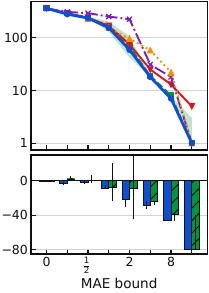}\caption{sigmoid8}\label{fig:mae-sigmoid8}\end{subfigure}\hfill%
\begin{subfigure}[t]{0.195\textwidth}\centering\includegraphics{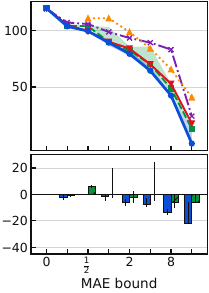}\caption{sad8}\label{fig:mae-sad8}\end{subfigure}\hfill%
\begin{subfigure}[t]{0.195\textwidth}\centering\includegraphics{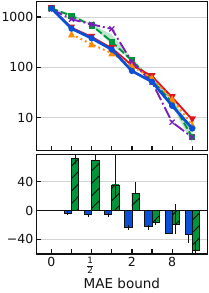}\caption{isqrt16}\label{fig:mae-isqrt16}\end{subfigure}\hfill%
\begin{subfigure}[t]{0.195\textwidth}\centering\includegraphics{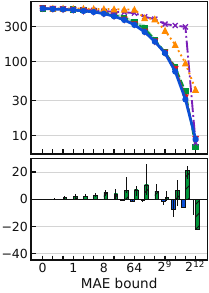}\caption{mul8}\label{fig:mae-mul8}\end{subfigure}
\caption{Gate count against MAE bound, with every input scored exhaustively. The upper row shows the size of each method. The lower row shows the change in size of \tool{} relative to gate-level pruning, for the search seeded from the pruning trajectory (blue) and from the exact circuit (green, hatched).}
\label{fig:mae}
\end{figure*}

\Cref{fig:mae} compares \tool{} with greedy ALS under MAE bounds, with the median over three seeds. The targets are small enough for exhaustive scoring, so the comparison isolates the circuit search. Started from the pruning trajectory, \tool{} matches or improves on GLP at all 70 bounds of seven targets, most on the non-arithmetic and composite targets. It needs 21\% and 46\% fewer gates on sigmoid8 at an MAE of 2 and 8 and 23\% and 32\% fewer on isqrt16. At an MAE of 16, it needs 22\% fewer gates on sad8 and 9\% fewer on mac4, and on add8, mul6 and mul8, it needs at most 2\%, 7\% and 8\% fewer. Started from the exact circuit, \tool{} trails GLP at many bounds of the arithmetic targets, so the tie mutation and the pruning seed together give the search its advantage. SASIMI trails both at most bounds. Precision scaling, which truncates inputs and outputs, wins on isqrt16 up to an MAE of 1, with 285 against 376 gates at an MAE of $1/2$, and \tool{} is smaller from an MAE of 2 onward. Against the hand-designed LOA adders \cite{mahdiani2010bio}, \tool{} needs 50, 32 and 23 gates instead of 57, 41 and 33 at an MAE of 1, 4 and 8. GLP takes at most 53~s on mul8, whereas \tool{} runs 2000 generations with all-input scoring in 17~s on add8 and 5~min on mul8.

\subsection{Engine Performance}
\label{sec:eval-engine}

\begin{figure*}[t]
\centering
\includegraphics{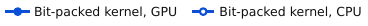}\\[1pt]
\begin{subfigure}[t]{0.205\textwidth}\centering\includegraphics{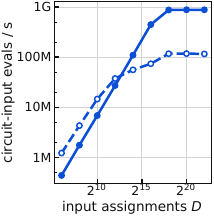}\caption{Input scaling}\label{fig:sys-D}\end{subfigure}\hfill%
\begin{subfigure}[t]{0.205\textwidth}\centering\includegraphics{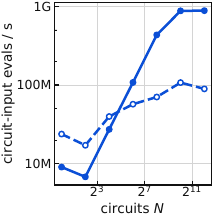}\caption{Batch scaling}\label{fig:sys-N}\end{subfigure}\hfill%
\begin{subfigure}[t]{0.205\textwidth}\centering\includegraphics{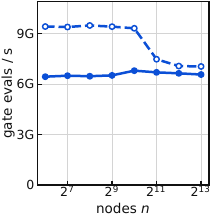}\caption{Circuit scaling}\label{fig:sys-n}\end{subfigure}\hfill%
\begin{subfigure}[t]{0.37\textwidth}\centering\includegraphics{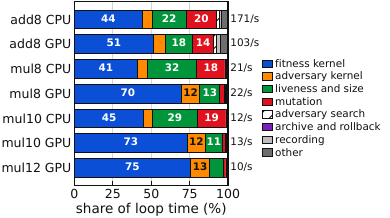}\caption{Loop time breakdown}\label{fig:sys-breakdown}\end{subfigure}
\caption{Execution engine of \tool{} on the GPU (solid) and the CPU (dashed). (a)--(c) Throughput of the bit-packed kernel. (d) Share of the co-evolution loop spent in each phase, with generations per second.}
\label{fig:engine}
\end{figure*}

\begin{table}[t]
\centering
\caption{Runtime in milliseconds to evaluate approximate-adder netlists on $2^{20}$ input pairs, with the speed relative to Verilator in parentheses.}
\label{tab:throughput}
\footnotesize
\setlength{\tabcolsep}{1.2pt}
\begin{tabular}{@{}lcccc@{}}
\toprule
Evaluator & Build & 8-bit & 10-bit & 12-bit \\
\midrule
Icarus Verilog & 13.7 & 3500 ($0.006\times$) & 4724 ($0.005\times$) & 5342 ($0.004\times$) \\
Verilator & 462 & 21.1 ($1.0\times$) & 23.5 ($1.0\times$) & 22.6 ($1.0\times$) \\
\tool{}, CPU & -- & 49.5 ($0.43\times$) & 38.4 ($0.61\times$) & 50.9 ($0.44\times$) \\
\tool{}, GPU & -- & 2.86 ($7.4\times$) & 3.49 ($6.7\times$) & 4.18 ($5.4\times$) \\
\bottomrule
\end{tabular}
\end{table}

\Cref{fig:sys-D,fig:sys-N,fig:sys-n} vary one dimension of a batch each on both devices. They vary the input assignments $D$ for 64 circuits of 256 nodes, the circuits $N$ for 256 nodes and $2^{14}$ inputs, and the nodes $n$ for 16 circuits and $2^{14}$ inputs. The GPU sustains up to $8.8\times10^{8}$ circuit-input evaluations, or $2.1\times10^{11}$ gate evaluations, per second, $7.5\times$ the CPU at the same shape. A GPU call takes a constant 9.5~ms for 64 circuits of 256 nodes on up to $2^{16}$ inputs, about 37~$\mu$s per node, since each of the $n$ dependent steps launches a fixed sequence of kernels. The GPU therefore overtakes the CPU only beyond $2^{18}$ to $2^{20}$ circuit-input pairs per call and saturates at about $2^{24}$. This behavior makes it essential to batch all lanes and all candidates into one call. From 64 to 8192 nodes, gate throughput stays between $6.4\times10^{9}$ and $6.8\times10^{9}$ per second on the GPU and between $7.0\times10^{9}$ and $9.5\times10^{9}$ on the CPU. A sweep thus scales about linearly with the circuit.

\Cref{tab:throughput} compares the engine with Verilator \cite{verilator}, which compiles a netlist into optimized C++ and serves as the reference, and with Icarus Verilog \cite{icarus}. The benchmark uses adder netlists with $2^{20}$ input pairs and matching output checksums, the speed flags of the Verilator manual and in-process times. The kernel of \tool{} runs $5.4\times$ to $7.4\times$ faster than Verilator on the GPU, in 2.9 to 4.2~ms for 89 to 133 nodes. On the CPU with one circuit per call, it runs at $0.43\times$ to $0.61\times$ the speed of Verilator, and Icarus Verilog runs $166\times$ to $237\times$ slower than Verilator. The Build column shows the larger advantage in a search, which creates a new netlist for every candidate. Verilator spends 0.46~s on an incremental rebuild, as long as the search on mul8 needs for about 1300 candidate circuits. \tool{} instead evaluates a new circuit as data in its next kernel call.

\Cref{fig:sys-breakdown} attributes the time of the co-evolution loop to its phases. A generation of mul8 evaluates 128 offspring on about 1400 inputs, or about $2^{17.5}$ circuit-input pairs, which lies far below the saturation of the GPU. The GPU therefore runs the loop at about the rate of the CPU, with 22 against 21 generations per second on mul8. On the GPU, the fitness kernel takes 51\% to 75\% of the loop, the adversary kernel 8\% to 13\%, in line with \cref{sec:cost}, the size analysis 9\% to 18\%, and archive maintenance and rollback at most 0.3\%. The GPU thus pays off on large evaluations, such as all-input fitness and exhaustive certification.

\begin{figure*}[t]
\centering
\includegraphics[width=\textwidth]{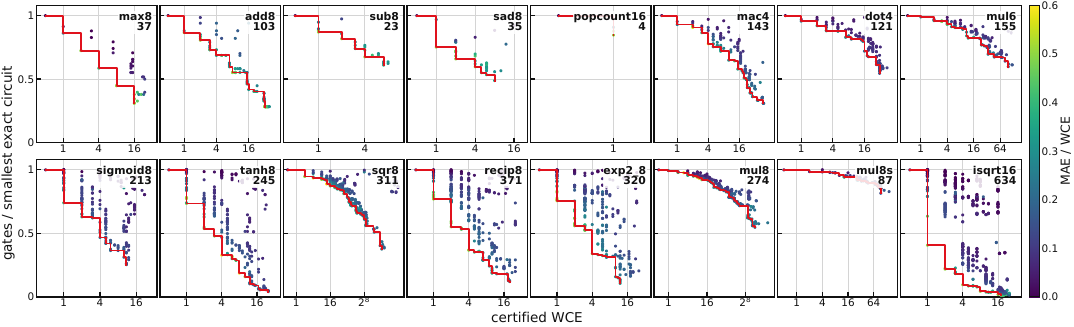}
\caption{Circuits of the \tool{} library, as the gate count of each circuit relative to the smallest exact circuit against its certified WCE, colored by the ratio of its MAE to its WCE, with the front in red.}
\label{fig:library}
\end{figure*}

\begin{figure*}[t]
\centering
\includegraphics{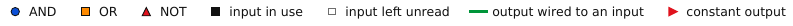}\\[1pt]
\begin{subfigure}[t]{0.312\textwidth}\centering\includegraphics{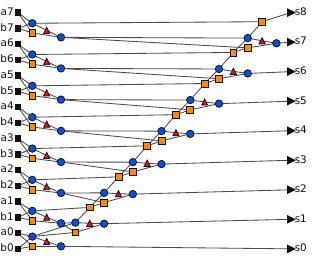}\caption{Exact, 67 gates, depth 18}\label{fig:topo-0}\end{subfigure}\hfill%
\begin{subfigure}[t]{0.258\textwidth}\centering\includegraphics{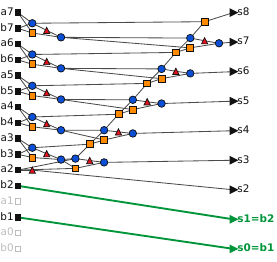}\caption{WCE 4, 46 gates, depth 14}\label{fig:topo-4}\end{subfigure}\hfill%
\begin{subfigure}[t]{0.204\textwidth}\centering\includegraphics{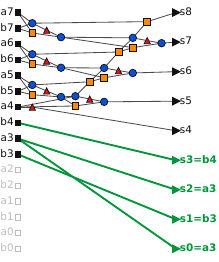}\caption{WCE 16, 28 gates}\label{fig:topo-16}\end{subfigure}\hfill%
\begin{subfigure}[t]{0.178\textwidth}\centering\includegraphics{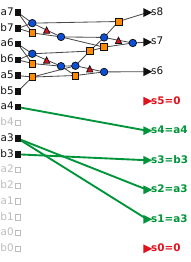}\caption{WCE 32, 19 gates}\label{fig:topo-32}\end{subfigure}
\caption{Topology of four add8 circuits of the library, namely the exact adder and the smallest circuits with a certified WCE of at most 4, 16 and 32. All four are drawn on one scale from the inputs on the left to the sum bits on the right.}
\label{fig:topology}
\end{figure*}

\section{The \tool{} Circuit Library}
\label{sec:library}

The lanes of a run pass through many feasible circuits, which we collect into a library of approximate circuits for the design, the test and the vulnerability assessment of approximate hardware.

\begin{table}[t]
\centering
\caption{Content of the \tool{} library.}
\label{tab:library}
\small
\setlength{\tabcolsep}{4pt}
\begin{tabular}{@{}llrrrr@{}}
\toprule
Target & Function & Circuits & Front & WCEs & Gates \\
\midrule
add8 & $a+b$ & 103 & 44 & 29 & 19--67 \\
sub8 & $a-b$ & 23 & 20 & 9 & 47--77 \\
sad8 & $|a-b|$ & 35 & 34 & 10 & 63--129 \\
max8 & $\max(a,b)$ & 37 & 31 & 16 & 18--58 \\
mul6 & $a\cdot b$ & 155 & 79 & 55 & 165--276 \\
mul8 & $a\cdot b$ & 274 & 140 & 117 & 289--528 \\
mul8s & $a\cdot b$, signed & 87 & 62 & 44 & 639--784 \\
sqr8 & $x^2$ & 311 & 153 & 104 & 181--481 \\
mac4 & $a\cdot b+c$ & 143 & 98 & 36 & 53--171 \\
dot4 & $a\cdot b+c\cdot d$ & 121 & 86 & 29 & 150--275 \\
isqrt16 & $\lfloor\sqrt{x}\rfloor$ & 634 & 398 & 25 & 18--1491 \\
popcount16 & bit count & 4 & 4 & 2 & 138--163 \\
sigmoid8 & sigmoid & 213 & 118 & 19 & 91--360 \\
tanh8 & $\tanh$ & 245 & 155 & 24 & 15--360 \\
exp2\_8 & exponential & 320 & 171 & 24 & 55--518 \\
recip8 & reciprocal & 371 & 173 & 24 & 59--491 \\
\midrule
Total & & 3076 & 1766 & & \\
\bottomrule
\end{tabular}
\end{table}

\textbf{Harvest.} For each of 16 targets with at most $2^{16}$ inputs, we run four searches with three seeds. The searches are the co-evolution under WCE bounds, the search under MAE bounds from the exact circuit and from the pruning trajectory, and a search under bounds on the error rate (ER). Each search uses four bounds per octave, on a sample of 1024 inputs under WCE bounds and of 4096 inputs otherwise. The harvest records every circuit that a lane adopts, 3.3 million in total, and scores each on every input. It keeps the circuits that no other circuit of the target dominates in gate count, depth, WCE, MAE, ER, mean squared error, worst-case relative error and mean relative error distance (MRED), so every metric in the library is exact. Of the 14\,927 circuits that pass this filter, 5764 meet a quality floor of at least one gate, a WCE within 10\% of the output range and an MRED within 10\%. On add8, the floor admits a WCE of up to 51 and removes, for example, the adders with a WCE of 64. On mul8, it removes the multipliers that return large products for a zero operand. For the removed mul8 circuits near a front, the inputs with a zero operand cause a median of 94\% of the relative error, and only 298 of 2423 mul8 circuits pass the floor. The library releases the 3076 circuits of the floor whose gate count lies within 2\% of the front of at least one of six error metrics.

\textbf{Content.} \Cref{tab:library} lists the circuits per target, the 1766 circuits on a front and the distinct certified WCE values, and \cref{fig:library} shows their distribution. The targets cover adders and multipliers and composite operators such as the absolute difference, the multiply-accumulate unit and a dot product. They also cover nonlinear functions, namely the integer square root, a population count, a reciprocal, an exponential and two activation functions. Each entry carries its certified WCE with an input that attains it and the number of such inputs. It also records the largest positive and negative error, the bias, the error percentiles up to the 99.99th, the Hamming distance, the gate counts, the depth and a transistor count from Yosys \cite{wolf2013yosys}. Each circuit comes as Verilog, Python and C, with a loader that selects, for example, the smallest circuit under a WCE budget. The witness input serves as a directed test of the unit in a larger system and identifies the input that the adversary of \cref{sec:problem} would select. \Cref{fig:topology} shows four add8 circuits that the loader returns for different WCE budgets. The search keeps the carry chain of the upper bits, leaves the lower input bits unread and wires the lower sum bits to single inputs. The circuits shrink from 67 gates at a depth of 18 to 19 gates at a depth of 8 for a WCE of 32.

\textbf{Relation to existing libraries.} EvoApprox8b and EvoApproxLib \cite{mrazek2017evoapprox8b,mrazek2020libraries} provide evolved adders and multipliers with certified metrics, which \tool{} reproduces (\cref{sec:eval-evo}), and they hold the smaller signed multipliers. The \tool{} library complements them in three ways. First, its WCE levels are $1.8\times$ to $5.9\times$ as dense on shared functions, with 9 to 117 levels per target except for popcount16, whose output takes only 17 values. Second, every circuit carries a witness, a witness count and the error tail, which distinguish a circuit that reaches its WCE on a few inputs from one that reaches it on thousands. Third, the library covers twelve functions beyond adders and multipliers, which the front end of \cref{sec:spec} derives from an integer expression.

\section{Discussion and Outlook}
\label{sec:limitations}

\textbf{Worst-case awareness in approximate design.} Our results suggest that the worst case of an approximate circuit deserves the attention that its average error receives today. Random tests characterize the average error well and the worst case poorly, and any search that relies on them, greedy or evolutionary, learns to hide its errors from them. An adversary inside the synthesis loop turns the WCE from an estimate into a property that the search defends. The same adversary also audits circuits from other sources, as the study of EvoApproxLib shows, which makes it a natural step in the qualification of approximate hardware before deployment.

\textbf{From sampled evidence to guarantees.} Exhaustive certification ends at about $2^{32}$ inputs, and beyond that size \tool{} reports a lower bound that its adversary makes tight in our experiments. Formal methods provide a guarantee at a cost per query, and the two approaches complement each other. The adversary removes almost every violation at a low cost and leaves a single formal check per returned circuit \cite{ceska2017approximating}. This combination would open wide datapaths, such as 32-bit multipliers and floating-point units, to dependable approximation.

\textbf{Beyond designed errors.} The WCE bound covers the designed error of a fault-free circuit, whereas a deployed unit also encounters defects, aging, transient faults and fault attacks. The engine already simulates circuit variants that resemble stuck-at faults, so the adversary extends to these sources. A joint bound on designed and physical errors, under a threat model that includes fault injection, is the next step toward approximate units whose dependability holds in the field.

\textbf{From units to systems.} Applications experience the errors of many units that a datapath or a neural network composes, so system designers need worst-case bounds that compose as well. Certified per-unit worst cases with witness inputs, as the \tool{} library provides, form a starting point for the analysis of error propagation through a datapath. They also support accelerators that choose an approximate unit per layer under an application-level error budget.

\section{Conclusion}
\label{sec:conclusion}

Approximate circuits typically attain their worst case on few inputs, which random tests miss. Moreover, a search that checks the WCE on a sample, greedy or evolutionary, learns to place its errors where the sample does not look. \tool{} closes these error escapes by co-evolving the circuits with adversarial inputs on one bit-parallel GPU simulator. The WCE bound, the dependability specification of an approximate unit, thus holds beyond the tested inputs. \tool{} keeps all 150 WCE bounds, of which sampled evolutionary and greedy search violate 55 and 41, at the circuit size of exhaustive scoring. It also reaches the certified worst case of 493 of 500 published EvoApprox circuits and contributes a library of 3076 certified circuits. These results make sampled simulation with an evolved adversary a practical basis for dependable approximate hardware.

\section*{Use of Generative AI}

We disclose that this work used Claude (Opus 5.5 and Fable 5.2) from Anthropic through the Claude Code agent. Under the direction of the authors, the agent wrote and revised parts of the code of \tool{} for refactoring and creating scripts to run the experiments. We also use Claude for editorial tasks such as improving the figures to the desired visual styles of the authors, and editing the text of this manuscript. The authors reviewed all results, figures and text, and take full responsibility for the content of this paper.

\printbibliography

\end{document}